\documentclass[pdflatex,sn-mathphys-num]{sn-jnl}

\usepackage{graphicx}%
\usepackage{multirow}%
\usepackage{amsmath,amssymb,amsfonts}%
\usepackage{amsthm}%
\usepackage{mathrsfs}%
\usepackage[title]{appendix}%
\usepackage{xcolor}%
\usepackage{textcomp}%
\usepackage{manyfoot}%
\usepackage{booktabs}%
\usepackage{algorithm}%
\usepackage{algorithmicx}%
\usepackage{algpseudocode}%
\usepackage{listings}%

\theoremstyle{thmstyleone}%
\newtheorem{theorem}{Theorem}

\theoremstyle{thmstyletwo}%
\newtheorem{example}{Example}%
\newtheorem{remark}{Remark}%

\theoremstyle{thmstylethree}%
\newtheorem{definition}{Definition}%
\newtheorem{lemma}{Lemma}%
\newtheorem{corollary}{Corollary}%

\begin{document}

\title[Article Title]{New sets of sequences with low PAPR and low time-domain cross-correlation using complete graph}

\author[1]{\fnm{Tao} \sur{Yu}}\email{yutao14math@163.com}
\equalcont{These authors contributed equally to this work.}

\author*[2]{\fnm{Xingyu} \sur{Zheng}}\email{1461057931@qq.com}
\equalcont{These authors contributed equally to this work.}

\author[2]{\fnm{Yang} \sur{Yang}}\email{yang\_data@swjtu.edu.cn}
\equalcont{These authors contributed equally to this work.}

\author[3]{\fnm{Zhengchun} \sur{Zhou}}\email{zzc@swjtu.edu.cn}
\equalcont{These authors contributed equally to this work.}

\affil[1]{\orgdiv{School of Electronics and Communication Engineering}, \orgname{Sun Yat-sen University}, \orgaddress{\city{Shenzhen}, \postcode{518107}, \country{China}}}

\affil[2]{\orgdiv{School of Mathematics}, \orgname{Southwest Jiaotong University}, \orgaddress{\city{Chengdu}, \postcode{611756}, \country{China}}}

\affil[3]{\orgdiv{School of Information Science and Technology}, \orgname{Southwest Jiaotong University}, \orgaddress{\city{Chengdu}, \postcode{611756}, \country{China}}}

\abstract{Sequences with low peak-to-average power ratio (PAPR) and low time-domain cross-correlation play an important role in modern mainstream wireless communication systems such as 4G/5G. However, only limited work has been reported on constructing sequences with low PAPR and low time-domain cross-correlation, and in general, designing such sequences remains challenging. To date, the only known construction along this line relies on orthogonal Hamiltonian paths in complete graphs. In this paper, we further investigate this idea and propose a framework for constructing sequence sets with low PAPR and low time-domain cross-correlation, based on generalized Boolean functions and orthogonal Hamiltonian cycles (H-cycles) in complete graphs. Meanwhile, we establish a theoretical upper bound on the maximum number of orthogonal H-cycles in the complete graph $K_n$, and present three design schemes for orthogonal H-cycles that apply to any even $n$. As a result, three new classes of sequence sets are obtained, which exhibit favorable PAPR and time-domain cross-correlation properties. Furthermore, the parameters of these sequences are new and flexible.}


\maketitle

\section{Introduction}\label{sec1}

Sequence sets with low peak-to-average power ratio (PAPR) and low time-domain cross-correlation play an important role in orthogonal frequency division multiplexing (OFDM) systems. They can be used as sounding reference signals (SRS) for channel sounding and data demodulation \cite{Fiandrino-WCNC-2021,Zhou-WCNC-2012,GPP-2020-p,GPP-2020-pc}. In OFDM systems, high PAPR is a major issue that limits practical implementation \cite{Wunder-SPM-2013}.
In 1999, Davis and Jedwab proposed a method in \cite{Davis-TIT-1999} to control PAPR in OFDM systems using Golay complementary sequences whose PAPRs are bounded by 2. However, Golay complementary sequences are limited in length \cite{Borwein-MC-2003,Gibson-DCC-2011,Gibson-DCC-II-2011}. Subsequently, complementary sequence sets and Z-complementary sequences, both with more flexible lengths, were shown to also have low PAPR and can effectively control the PAPR of transmitted signals in OFDM systems \cite{Paterson-TIT-2000,Chen-ICL-2019}. Therefore, the design of such sequences has been extensively studied \cite{Chen-TIT-2016,Adhikary-ICL-2019,Gu-TIT-2020,Sarkar-TCOM-2020,Wang-TIT-2021,Yu-DM-2022,Shen-CCDS-2022}. In addition, in the uplink, OFDM signals need to have low time-domain cross-correlation for channel sounding and data demodulation \cite{Zhou-WCNC-2012}.
Recently, Yu \textit{et al.} proposed a method based on generalized Boolean functions and orthogonal Hamiltonian paths (H-paths) in complete graphs to control the PAPR and time-domain cross-correlation of OFDM signals using Golay orthogonal sequence sets \cite{Yu-TIT-2026}, where the PAPR is bounded by 2 and the maximum time-domain cross-correlation is bounded by $\sqrt{2N}$, with $N$ being the sequence length. Therefore, designing sequence sets with low PAPR and low time-domain cross-correlation is essential for ensuring the communication performance of OFDM systems.

Inner-product correlation is a special case of time-domain cross-correlation.
To date, considerable research has focused on constructing sequences with low PAPR and low inner-product correlation \cite{Yu-TCOM-2020,Yu-ICL-2020,Tian-ICL-2022,Liu-DCC-2023,Liu-TIT-2024,Xiang-FFA-2025}.
In 2020, Yu first proposed a method for constructing binary sequence sets with low PAPR and low inner-product correlation using binary Golay complementary sequences \cite{Yu-TCOM-2020}. The method relies on a random search for permutation sets associated with generalized Boolean functions whose corresponding difference is a bent function. Subsequently, Yu developed an algebraic construction based on quadratic form matrices, yielding binary sequence sets with low PAPR and low inner-product correlation and an overloading factor of at most 3 \cite{Yu-ICL-2020}.
Inspired by Yu's work and the relationship between bent functions and generalized Boolean functions, Tian \textit{et al.} further proposed a method for constructing binary sequence sets with low PAPR and low inner-product correlation, achieving an overloading factor of at most 4 \cite{Tian-ICL-2022}, which improves upon Yu's result by one.
In 2023, Liu \textit{et al.} proposed a class of sequence sets with low PAPR and low inner-product correlation based on extended Boolean functions, achieving an overloading factor of $2p$ by constructing more symplectic matrices, where $p$ is an odd prime \cite{Liu-DCC-2023}. In 2024, they further constructed sequence sets with a more flexible overloading factor using the bent and semi-bent properties of the Gold function \cite{Liu-TIT-2024}. More recently, Xiang \textit{et al.} constructed three new classes of such sequence sets with flexible parameters based on quadratic functions over finite fields \cite{Xiang-FFA-2025}.
In contrast, the design of sequence sets with low PAPR and low time-domain cross-correlation remains more challenging, and related work is relatively limited. Early studies, such as \cite{Liu-TIT-2018} and \cite{Tian-SPL-2020}, investigated time-domain correlation sequences under spectral constraints using combinatorial methods, but they focused on the correlation of sequences transformed from the frequency domain to the time domain (with single sampling) and did not address the PAPR issue. In \cite{Yang-TWC-2020} and \cite{Shen-TWC-2021}, researchers obtained sequence sets of length 12 with low PAPR and low time-domain cross-correlation through computer search, based on Golay complementary sequences and complementary sequence sets, respectively. However, a systematic construction method was still lacking.
Until recently, Yu \textit{et al.} \cite{Yu-TIT-2026} made a breakthrough by characterizing time-domain cross-correlation using the PAPR of sequences, providing an effective approach for designing low time-domain cross-correlation sequence sets. Furthermore, they combined generalized Boolean functions to propose a framework for constructing low PAPR and low time-domain cross-correlation sequence sets based on orthogonal H-paths in a complete graph, generating two classes of low PAPR and low time-domain cross-correlation sequence sets.

Inspired by the work in \cite{Yu-TIT-2026}, this paper also investigates the construction of sequence sets with low PAPR and low time-domain cross-correlation.
Since the construction in \cite{Yu-TIT-2026} is based on orthogonal H-paths, the length $2^n$ of the resulting sequence sets is limited to odd $n$.
Therefore, to design more low PAPR and low time-domain cross-correlation sequence sets of new lengths, this paper proposes a systematic method for constructing such sets by introducing mutually orthogonal Hamiltonian cycles (H-cycles) in the complete graph $K_n$ and combining them with generalized Boolean functions. Furthermore, we explore the upper bound on the maximum number of orthogonal H-cycles in the complete graph $K_n$ and propose three methods for constructing orthogonal H-cycles applicable to any even $n$. Finally, we obtain three new classes of sequence sets with low PAPR and low time-domain cross-correlation, which have lengths not previously achievable and thus provide more flexible parameter choices for engineering applications.

The structure of this paper is as follows. Section \ref{s2} introduces some basic concepts. Section \ref{s} elaborates on the construction and conclusions of orthogonal H-cycles in complete graphs, which play an important role in the construction of sequence sets with low PAPR and low time-domain cross-correlation. Section \ref{s5} details the construction method of sequence sets with low PAPR and low time-domain cross-correlation. Finally, in Section \ref{s7}, the work of this paper is summarized.

\section{Preliminaries} \label{s2}

For convenience, we first introduce some basic notation and terminology for sequences used throughout this paper.
\begin{itemize}
  \item A complex sequence $\mathbf{A}=(A_0,A_1,\dots,A_{N-1})\in \mathbb{C}^N$ is called  unimodular  if $|A_i|=1$ for all $0\le i\le N-1$.
  \item The complex sequence $\mathbf{A}$ considered in this paper is unimodular and $q$-ary ($q\ge 2$), i.e., $A_i=\omega^{a_i}$, where $\omega=e^{2\pi\sqrt{-1}/q}$, and $\mathbf{a}=(a_0,a_1,\dots,a_{N-1})\in \mathbb{Z}_q^N$ is a sequence over $\mathbb{Z}_q$.
  \item $A^*$ denotes the conjugate of $A$.
\end{itemize}

\subsection{PAPR and Time-Domain Correlation of Sequences}

The peak-to-average power ratio (PAPR) is a critical metric for evaluating the peak power of signals in OFDM systems, defined as follows.

\begin{definition}
For a complex sequence $\mathbf{A}=(A_0,A_1,\dots,A_{N-1})$ of length $N$, its PAPR is defined as follows \cite{Litsyn-CUP-2007}:
\begin{align}\label{eq-papr-def}
  \text{PAPR}(\mathbf{A}) = \frac{1}{N}\max_{0\le t<1}|S_{\mathbf{A}}(t)|^2.
\end{align}
Here, $S_{\mathbf{A}}(t)$ denotes the complex envelope of the time-domain signal corresponding to sequence $\mathbf{A}$, given by
\begin{align}\label{eq-papr-pat1}
  S_{\mathbf{A}}(t) = \sum_{n=0}^{N-1}A_n e^{2\pi\sqrt{-1}nt}, \quad 0\le t<1.
\end{align}
\end{definition}

For sequence $\mathbf{A}$, it can be readily verified that the instantaneous power of its time-domain signal is related to the aperiodic correlation of the sequence $\mathbf{A}$, i.e.,
\begin{align}\label{eq_papr_acorr}
  |S_{\mathbf{A}}(t)|^2 = \rho_{\mathbf{A}}(0)+2\mathcal{R}\left\{\sum_{k=1}^{N-1}\rho_{\mathbf{A}}(k)e^{2\pi \sqrt{-1} k t}\right\},
\end{align}
where $\rho_{\mathbf{A}}(k)= \sum_{i=0}^{N-1-k}A_iA_{i+k}^{*}, k \in \{0,1,\dots,N-1\} $ denotes the aperiodic correlation of sequence $\mathbf{A}$, and $\mathcal{R}\{x\}$ represents the real part of $x$. Furthermore, it is easy to see that the instantaneous-to-average power ratio of sequence $\mathbf{A}$ is $I_{\mathbf{A}}(t) = \frac{|S_{\mathbf{A}}(t)|^2}{N}$, which reflects the instantaneous power fluctuation of the sequence. In particular, $\text{PAPR}(\mathbf{A}) = \max\limits_{0\le t<1}I_{\mathbf{A}}(t)$.

In the multi-user scenario of OFDM systems, the performance of timing synchronization and channel estimation is directly determined by the time-domain cross-correlation function of the sequences, which is defined as follows.

\begin{definition}\label{shiyu-corr}
Let $\mathbf{A}_m$ and $\mathbf{A}_u$ be two complex sequences of length $N$, and their corresponding time-domain signals are expressed respectively as
\begin{align*}
\begin{split}
  S_{\mathbf{A}_m}(t) &= \sum_{n=0}^{N-1}A_{m,n}e^{2\pi\sqrt{-1}nt},~0\le t<1,\\
  S_{\mathbf{A}_u}(t) &= \sum_{n=0}^{N-1}A_{u,n}e^{2\pi\sqrt{-1}nt},~0\le t<1.
\end{split}
\end{align*}
Here, $S_{\mathbf{A}_m}(t)$ and $S_{\mathbf{A}_u}(t)$ are both periodic signals with period 1. Then the time-domain cross-correlation function of sequences $\mathbf{A}_m$ and $\mathbf{A}_u$ is defined as \cite{Yu-TIT-2026}
\begin{align}
  R_{\mathbf{A}_m,\mathbf{A}_u}(\tau)= \int_{0}^{1}S^*_{\mathbf{A}_m}(t)S_{\mathbf{A}_u}(t+\tau)\,dt,~0\le \tau<1.
\end{align}
In particular, when $\mathbf{A}_m=\mathbf{A}_u$, $R_{\mathbf{A}_m,\mathbf{A}_u}(\tau)$ is called the time-domain auto-correlation function, abbreviated as $R_{\mathbf{A}_m}(\tau)$.
\end{definition}

The maximum value of the time-domain cross-correlation function of sequences can be expressed in terms of their PAPR, as shown in the following lemma.

\begin{lemma}[\cite{Yu-TIT-2026}]\label{corr-papr}
Let $\mathbf{A}_m$ and $\mathbf{A}_u$ be two complex  sequences of length $N$. Then
\begin{align}\label{eq-max-corr-sy-papr}
  R_{\max}(\mathbf{A}_m,\mathbf{A}_u)= \sqrt{N\cdot\text{PAPR}(\mathbf{\mathbf{A}^*_m\odot \mathbf{A}_u})}.
\end{align}
Here, $R_{\max}(\mathbf{A}_m,\mathbf{A}_u)=\max\limits_{0\le \tau<1} |R_{\mathbf{A}_m,\mathbf{A}_u}(\tau)|$, and $\odot$ denotes the Hadamard product.
\end{lemma}

Moreover, according to Lemma \ref{corr-papr}, the time-domain auto-correlation properties of sequences are independent of the specific choice of sequences. Therefore, in what follows we will focus only on the time-domain cross-correlation characteristics of the sequence set.

\begin{definition}\label{shiyu-corr-max}
Let $\mathcal{A}=\{\mathbf{A}_1,\mathbf{A}_2,\dots,\mathbf{A}_{M}\}$ be a set of $M$ complex sequences of length $N$, and define
\begin{align*}
\begin{split}
  \delta_{\max}(\mathcal{A})&= \max\{R_{\max}(\mathbf{A}_m,\mathbf{A}_u)\mid 1\le m\neq u \le M\}, \\
  \text{PAPR}(\mathcal{A}) &= \max\{\text{PAPR}(\mathbf{A}_m)\mid 1\le m \le M\}.
\end{split}
\end{align*}
We say that $\mathcal{A}$ is an $(M,N,\delta,\gamma)$-complex sequence set if $\mathcal{A}$ consists of $M$ complex sequences of length $N$ and satisfies $\delta=\delta_{\max}(\mathcal{A})$ and $\gamma=\text{PAPR}(\mathcal{A})$.
\end{definition}

\begin{lemma}[\cite{Yu-TIT-2026}]\label{tdc-bound}
Let $\mathcal{A}=\{\mathbf{A}_1,\mathbf{A}_2,\dots,\mathbf{A}_{M}\}$ be a sequence set consisting of $M$ complex sequences of length $N$. Then
$$\delta_{\max}(\mathcal{A}) \ge \sqrt{N}.$$
\end{lemma}

The objective of this paper is to construct such $(M,N,\delta,\gamma)$-complex sequence sets, characterized by a large set size $M$, flexible length $N$, and low values of $\delta$ and $\gamma$. As established in Lemma \ref{corr-papr}, a fundamental approach to constructing sequence sets with low PAPR and low time-domain cross-correlation is to employ complementary sequences. This paper focuses on complementary sequence sets, and related results will be presented in the following subsection.

\subsection{Complementary Sequence Sets and Complementary Orthogonal Sequence Sets}

\begin{definition}
Let $\mathcal{A}=\{\mathbf{A}_1,\mathbf{A}_2,\dots,\mathbf{A}_{M}\}$ be a set of $M$ complex sequences of length $N$. If
    \begin{align*}
      \sum_{m=1}^{M}\rho_{\mathbf{A}_m}(k)=0,~~k \in \{1,\dots,N-1\},
  \end{align*}
then $\mathcal{A}$ is called a complementary sequence set with parameters $(M,N)$, abbreviated as an $(M,N)$-CSS. Here, each sequence $\mathbf{A}_m$ is referred to as a complementary sequence.
\end{definition}

In particular, for an $(M,N)$-CSS $\mathcal{A}$, when $M=2$, it reduces to a Golay complementary pair \cite{Golay-TIT-1961}. Furthermore, from (\ref{eq_papr_acorr}) we have
$$\sum_{m=1}^M|S_{\mathbf{A}_m}(t)|^2 = \sum_{m=1}^M\rho_{\mathbf{A}_m}(0)+2\mathcal{R}\left\{\sum_{k=1}^{N-1}\sum_{m=1}^M\rho_{\mathbf{A}_m}(k)e^{2\pi \sqrt{-1} k t}\right\}=MN.$$
Then, by (\ref{eq-papr-def}), it follows that $\text{PAPR}(\mathbf{A}_m) \le M$. In other words, the PAPR upper bound for complementary sequences within an $(M,N)$-CSS $\mathcal{A}$ is determined by the set size $M$. However, the subject of this paper is sequence sets with low PAPR. Therefore, we only consider complementary sequences from $(4,N)$-CSS. Note that hereafter, the term ``complementary sequence" in this paper specifically refers to sequences from $(4,N)$-CSS.
Building on this, and combining the result from Lemma \ref{corr-papr}, we define the following sequence set characterized by low PAPR and low time-domain cross-correlation.

\begin{definition}\label{new-o-GCS}
Let $\mathcal{A}=\{\mathbf{A}_1,\mathbf{A}_2,\dots,\mathbf{A}_{M}\}$ be a set of $M$ complex sequences of length $N$. If
\begin{enumerate}
  \item For $\forall m \in \{1,2,\dots,M\}$, the sequence $\mathbf{A}_m$ is a complementary sequence,
  \item For $\forall m\neq n \in \{1,2,\dots,M\}$, the sequence $\mathbf{A}_m^*\odot \mathbf{A}_n$ is a complementary sequence,
\end{enumerate}
then $\mathcal{A}$ is called a complementary orthogonal sequence set.
\end{definition}

It can be readily verified that for a complementary orthogonal sequence set $\mathcal{A}$, we have $\text{PAPR}(\mathcal{A}) \le 4$ and $\delta_{\max}(\mathcal{A}) \le \sqrt{4N}$, where $N$ is the sequence length. Now, the problem we address is how to design complementary orthogonal sequence sets. Before proceeding, we first review some relevant results on complementary sequence sets.

\subsection{Generalized Boolean Functions}

The concept of complementary sequence sets was first introduced by Tseng \cite{Tseng-TIT-1972} in 1972. A fundamental method for constructing complementary sequence sets, proposed by Paterson \cite{Paterson-TIT-2000} in 2000, employs generalized Boolean functions. Each generalized Boolean function
$$
f(x)=f(x_0,x_1,\dots,x_{n-1}): \{0,1\}^n\rightarrow \mathbb{Z}_q
$$
corresponds to a sequence $\mathbf{a}_f=\left(f(0),f(1),\dots,f(2^n-1)\right)$ over $\mathbb{Z}_q$ of length $N=2^n$, where \(q\ge 2\). For \(0\le i\le 2^n-1\), the binary representation of \(i\) is \(i=\sum_{\lambda=0}^{n-1}i_{\lambda}2^{\lambda}\) with \(i_{\lambda}\in \{0,1\}\), and thus \(f(i)=f(i_0,i_1,\dots,i_{n-1})\). Subsequently, from the sequence $\mathbf{a}_f$, a $q$-ary complex sequence $\mathbf{A}_f=\left(\omega^{f(0)},\omega^{f(1)},\dots,\omega^{f(N-1)}\right)$ of length $N=2^n$ can be obtained, where $\omega=e^{2\pi \sqrt{-1}/q}$.
In particular, let $Q: \{0,1\}^n \rightarrow \mathbb{Z}_q$ be the generalized Boolean function defined by
$$
Q(x_0, \dots, x_{n-1}) = \sum_{0\le i<j<n} q_{ij}x_ix_j
$$
where $q_{ij} \in \mathbb{Z}_q$, so that $Q$ is a quadratic form in \(n\) variables over \(\mathbb{Z}_q\). We associate a labeled graph $G(Q)$ on \(n\) vertices with $Q$ as follows. We label the vertices of $G(Q)$ by $0, 1, \dots, n-1$ and join vertices \(i\) and \(j\) by an edge labeled $q_{ij}$ if $q_{ij} \neq 0$.

\begin{lemma}(\cite[Th. 12]{Paterson-TIT-2000})\label{L-GDJ}
Let $q\ge 2$ be even and $n\ge 2$, and let
\begin{align}\label{eq-paterson2000cssqf}
f(x) = Q(x) + \sum_{j=0}^{n-1} c_j x_j + c,
\end{align}
where $c_j, c \in \mathbb{Z}_q$, $Q(x)$ is the quadratic part of $f(x)$, and the graph $G(Q)$ contains $k$ distinct vertices $J = \{j_1, j_2, \dots, j_k\}$. If these $k$ vertices and their incident edges are removed, the graph $G(Q)$ forms a path. Let $a$ denote an end vertex of this path. Then the complex sequence set corresponding to the function set
    \begin{align*}
        \left\{f(x)+{q\over2}\left(\sum\limits_{\alpha=1}^kd_\alpha x_{j_{\alpha}}+dx_a\right) \;\middle|\; d,d_\alpha\in\{0,1\},1\le\alpha\le  k\right\}
    \end{align*}
forms a complementary sequence set with parameters $(2^{k+1}, 2^n)$.
\end{lemma}

\begin{figure}[!htp]
  \centering
  \includegraphics[draft=false,width=0.70\textwidth]{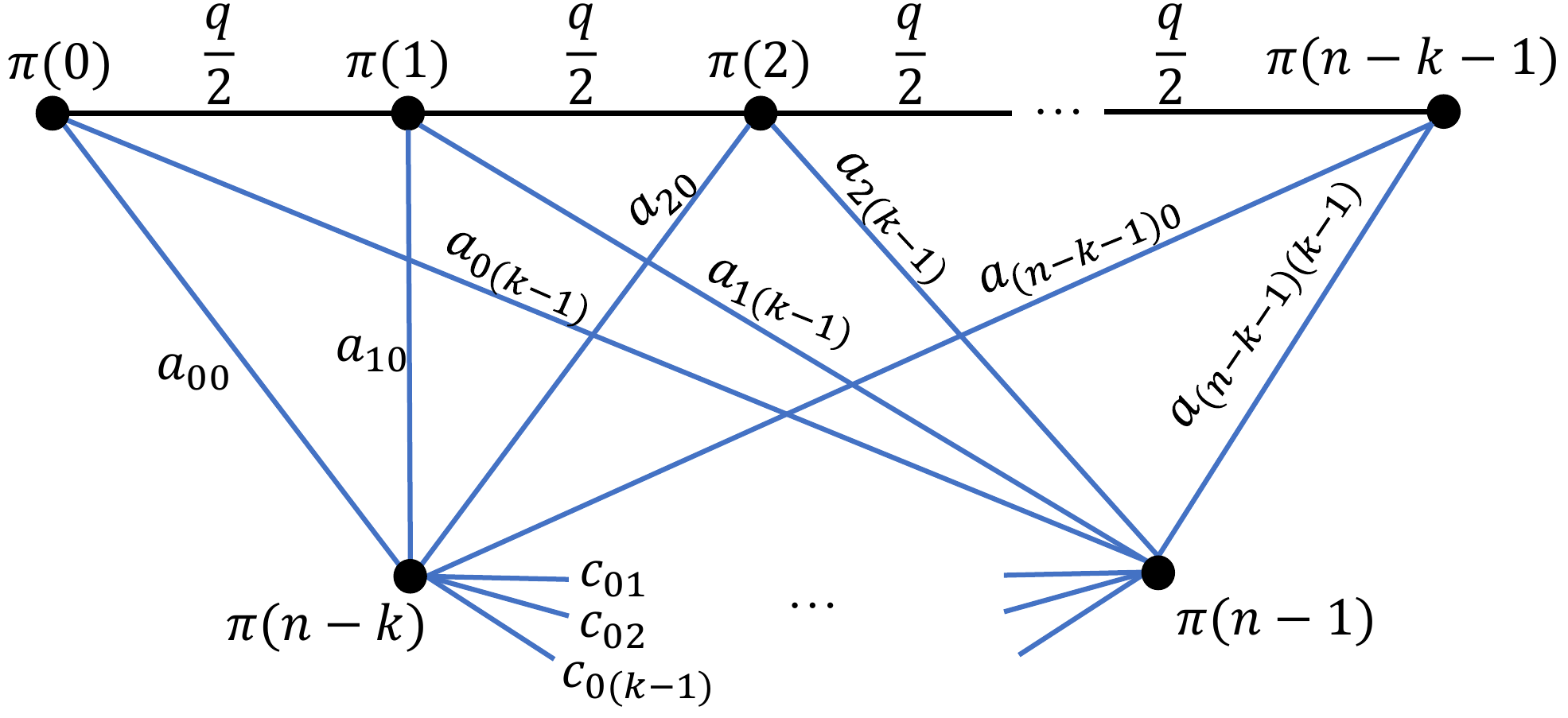}
  \vspace{-0.5em}
  \caption{The graph corresponding to the quadratic form $Q(x)$}\label{fig-paterson2000cssqf}
\end{figure}

\begin{figure}[!htp]
  \centering
  \includegraphics[draft=false,width=0.65\textwidth]{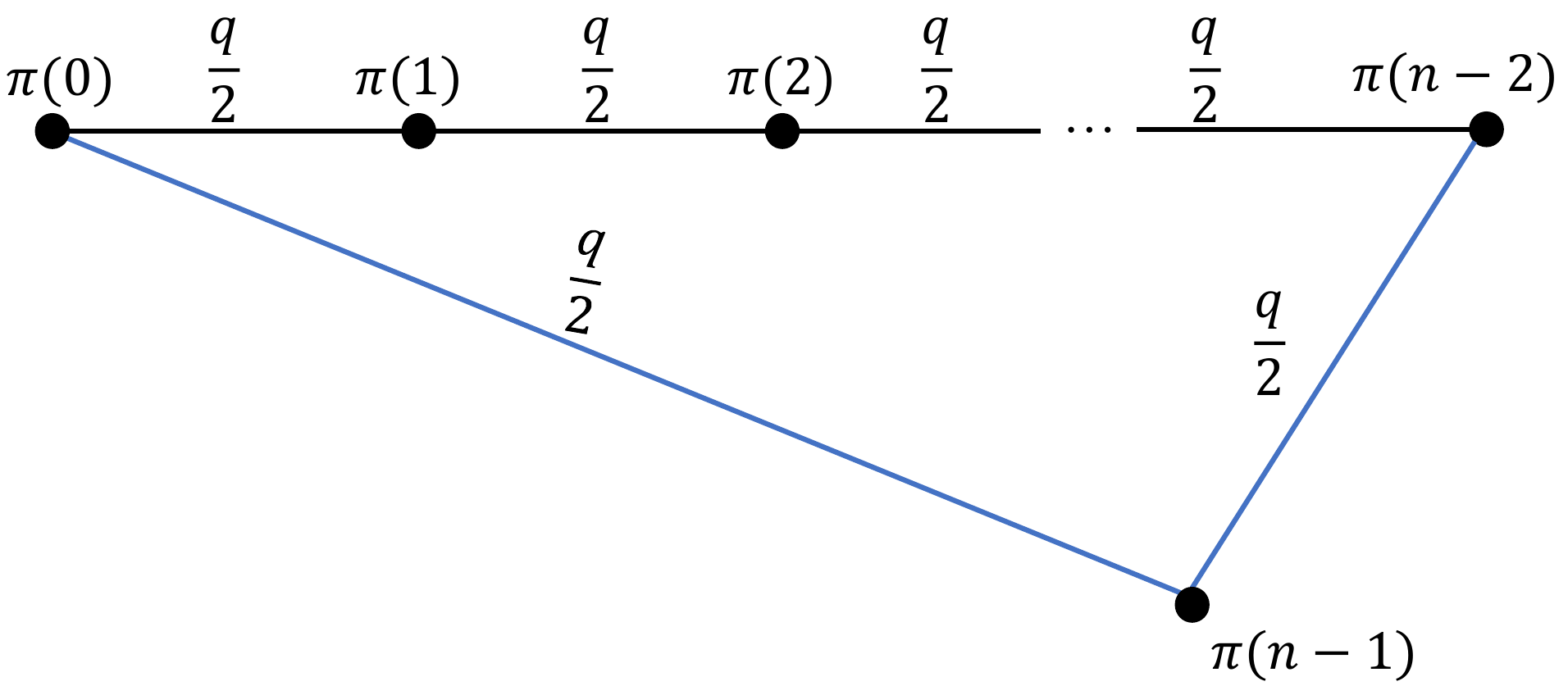}
  \vspace{-0.6em}
  \caption{The graph corresponding to the quadratic form $Q(x)$ in \eqref{eq-paterson-qx1}}\label{fig-paterson2000cssqf-1}
\end{figure}

In Lemma \ref{L-GDJ}, the association graph $G(Q)$ of the quadratic form $Q(x)$ can be represented by Figure \ref{fig-paterson2000cssqf}. It consists of a path and $k$ isolated vertices. In Figure \ref{fig-paterson2000cssqf}, $\pi(n-k)\sim\pi(n-1)$ are the $k$ vertices that have been removed, and the blue lines correspond to the edges associated with these vertices. Therefore, the quadratic form used in Lemma \ref{L-GDJ} can be expressed explicitly as
\begin{equation}\label{eq-paterson-qx}
\begin{split}
    Q(x) &= \frac{q}{2}\sum_{i=0}^{n-k-2}x_{\pi(i)}x_{\pi(i+1)}
    +\sum_{i=0}^{n-k-1}\sum_{j=0}^{k-1}a_{ij}x_{\pi(i)}x_{\pi(n-k+j)} \\
    &\quad +\sum_{0\le i<j< k}c_{ij}x_{\pi(n-k+i)}x_{\pi(n-k+j)},
\end{split}
\end{equation}
where $\pi$ is a permutation of the set $\{0,1,2,\dots,n-1\}$, and $a_{ij}, c_{ij} \in \mathbb{Z}_q$. It can be observed that Lemma \ref{L-GDJ} can yield complementary sequence sets with different set sizes. However, this paper focuses only on complementary sequences from sets of size 4, i.e., the case where $k=1$. Furthermore, if we additionally consider the case where $a_{i,0}=0$ for $1 \le i \le n-3$, and $a_{00}=a_{(n-2)0}=\frac{q}{2}$, the quadratic form $Q(x)$ becomes
\begin{align}\label{eq-paterson-qx1}
    Q(x) &= {\frac{q}{2}}\sum\limits_{i=0}^{n-2}x_{\pi(i)}x_{\pi(i+1)}
    +{\frac{q}{2}}x_{\pi(n-1)}x_{\pi(0)},
\end{align}
as shown in Figure \ref{fig-paterson2000cssqf-1}, this clearly corresponds to the $n$ edges $\{\overline{\pi(i)\pi(i+1)},\overline{\pi(n-1)\pi(0)} \mid 0\le i\le n-2\}$ in the complete graph $K_n$ with vertex set $\{0,1,2,\dots,n-1\}$, which exactly form a Hamiltonian cycle (H-cycle) of $K_n$ (see Definition \ref{d-H-p-c}).
For notational convenience, we adopt the convention $\pi(i)=\pi(i \bmod n)$. Based on this, (\ref{eq-paterson-qx1}) can be further rewritten as
\begin{align}\label{eq-paterson-qx2}
    Q(x) &= {\frac{q}{2}}\sum\limits_{i=0}^{n-1}x_{\pi(i)}x_{\pi(i+1)},
\end{align}
and the H-cycle can be expressed as $\{\overline{\pi(i)\pi(i+1)}\mid 0\le i\le n-1\}$.

To construct complementary orthogonal sequence sets with low PAPR and low time-domain cross-correlation, this paper designs complementary sequences based on the quadratic form in (\ref{eq-paterson-qx2}). It is easy to verify that the PAPR of the resulting complementary sequences does not exceed 4. Furthermore, in Section \ref{s}, we extend the concept of H-cycles by introducing an ``orthogonality" relationship between H-cycles in the complete graph $K_n$, thereby enabling the design of complementary orthogonal sequence sets that simultaneously achieve both low PAPR and low time-domain cross-correlation.

\section{Orthogonal Hamiltonian Cycles of the Complete Graph}\label{s}

In this section, we introduce the concepts of H-paths, H-cycles, orthogonal H-paths, and orthogonal H-cycles in the complete graph $K_n$. We also investigate an upper bound on the maximum number of orthogonal H-cycles in $K_n$. We then propose three constructions of orthogonal H-cycles, which are useful for generating sequence sets with both low PAPR and low time-domain cross-correlation.

Let $K_n$ denote the complete graph with $n$ vertices ($n\ge 3$), where the vertex set is $V=\{0,1,\dots,n-1\}$, and every pair of distinct vertices is connected by an edge, i.e., the edge set is $\{\overline{ij}\,(=\overline{ji})\mid 0\le i\neq j\le n-1\}$.

\begin{definition}\label{d-H-p-c}
A Hamiltonian cycle (H-cycle) in $K_n$ refers to a cycle formed by $n$ edges of $K_n$ such that the $n$ vertices are exactly $\{0,1,\dots,n-1\}$.
A Hamiltonian path (H-path) in $K_n$ refers to a path formed by $n-1$ edges of $K_n$ such that its $n$ vertices are exactly $\{0,1,\dots,n-1\}$.
\end{definition}

Generally, we use $C$ to denote the set of $n$ edges forming an H-cycle, and $P$ to denote the set of $n-1$ edges forming an H-path. Any H-cycle in $K_n$ has the following form
$$C=\{\overline{\pi(0)\pi(1)},\overline{\pi(1)\pi(2)},\dots,\overline{\pi({n-2})\pi({n-1})},\overline{\pi({n-1})\pi({0})}\},$$
and any H-path has the form
$$P=\{\overline{\pi(0)\pi(1)},\overline{\pi(1)\pi(2)},\dots,\overline{\pi({n-2})\pi({n-1})}\},$$
where $\pi$ is a permutation of $\{0,1,\dots,n-1\}$.
In a graph $G$, the degree of a vertex $v$, denoted by $\textrm{d}_G(v)$, is the number of edges incident to $v$.

\begin{definition}\label{H-Path-orthogonal}
Let $C$ and $C'$ be two H-cycles in $K_n$. The symmetric difference of $C$ and $C'$ is defined as the following edge set
\begin{equation*}\label{difference}
C\vartriangle C'\triangleq(C\cup C')\setminus (C\cap C').
\end{equation*}
If $C\vartriangle C'$ is an H-cycle in $K_n$, then $C$ and $C'$ are said to be orthogonal. Similarly, two H-paths $P$ and $P'$ in $K_n$ are said to be orthogonal if
\begin{equation*}
P\vartriangle P'\triangleq(P\cup P')\setminus (P\cap P')
\end{equation*}
is an H-path in $K_n$.
\end{definition}

\begin{example}[$n=4$]\label{E-H-C}
There are exactly three H-cycles in $K_4$, as illustrated in Figure \ref{H4_figure}, with explicit edge sets given by
\begin{equation*}
\begin{split}
C_1 = \{\overline{01}, \overline{12}, \overline{23}, \overline{30}\},  \quad C_2 = \{\overline{02}, \overline{21}, \overline{13}, \overline{30}\}, \quad
C_3 = \{\overline{02}, \overline{23}, \overline{31}, \overline{10}\}. &
\end{split}
\end{equation*}
It is straightforward to verify that these cycles are pairwise orthogonal, satisfying
$$
C_1 \vartriangle C_2 = C_3, \quad C_1 \vartriangle C_3 = C_2, \quad C_2 \vartriangle C_3 = C_1.
$$
\begin{figure}[!htp]
  \centering
  \includegraphics[draft=false,width=0.55\textwidth]{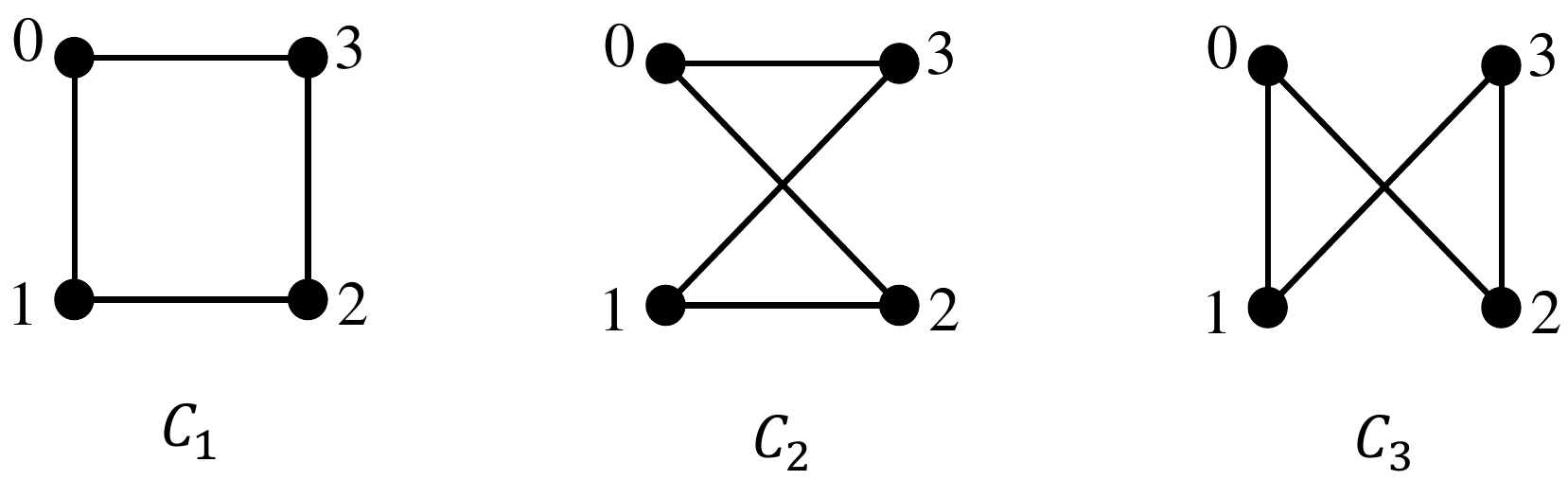}
  \vspace{-0.5em}
\caption{H-cycles in the complete graph $K_4$}\label{H4_figure}
\end{figure}
\end{example}

\begin{remark}\label{R-L-eo}
If $C$ and $C'$ are orthogonal H-cycles in $K_n$, then $|C \vartriangle C'| = |C| = |C'| = n$. Let $|C \cap C'| = s$. From the relation
$$
2n = |C| + |C'| = |C \vartriangle C'| + 2|C \cap C'| = n + 2s,
$$
it follows that if orthogonal H-cycles exist in $K_n$, then $n$ must be even and $s = \frac{n}{2}$. Similarly, if there exist orthogonal H-paths $P$ and $P'$ in $K_n$, then $n \ge 3$ is odd, and $P$ and $P'$ share exactly $s = \frac{n-1}{2}$ common edges.
\end{remark}

\subsection{Upper Bound on Orthogonal H-Cycles}

We now focus on the problem of determining the maximum number of mutually orthogonal H-cycles in $K_n$. A larger set of orthogonal H-cycles is desirable, as it allows for the subsequent design of complementary orthogonal sequence sets with larger set size $M$.
Let $H(n)$ denote the maximum number of mutually orthogonal H-cycles in the complete graph $K_n$ for even $n\ge 4$. As shown in Figure \ref{H4_figure}, $H(4)=3$. For even $n\ge 6$, we further establish an upper bound on $H(n)$.
Before doing so, we need the following lemma.

\begin{lemma}[\cite{Yu-TIT-2026}]\label{twoelement}
Let $r \geq 4$, and for each $1 \leq i \leq r$, let $S_i = \{x_i, y_i\}$ be a two-element set. If $|S_i \cap S_j| = 1$ holds for all $1 \leq i \neq j \leq r$, then these sets $S_i\,(1 \leq i \leq r)$ must share a common element. That is, $S_i = \{x, y_i\}$ and all $y_i\,(1 \leq i \leq r)$ are distinct.
\end{lemma}

\begin{theorem}\label{H-n-bound}
For even $n\ge 6$, $H(n)\le n-2$.
\end{theorem}
\begin{proof}
Let $\mathcal{C} = \{C_1, C_2, \dots, C_r\}\,(r \geq 4)$ be a set of mutually orthogonal H-cycles in the complete graph $K_n$, and let $V = \{0, 1, \dots, n-1\}$ be the vertex set of $K_n$, where $|V| = n$. For each $i$ ($1 \le i \le r$), let the two edges incident to vertex $n-1$ in $C_i$ be $\overline{(n-1)a_i}$ and $\overline{(n-1)b_i}$ ($0 \le a_i \ne b_i \le n-2$). For $1 \le i \ne j \le r$, the orthogonality implies that $C_i \vartriangle C_j = (C_i \cup C_j) \setminus (C_i \cap C_j)$ is an H-cycle in $K_n$. Since the degree of vertex $n-1$ in $C_i \vartriangle C_j$ is 2, the sets $\{\overline{(n-1)a_i}, \overline{(n-1)b_i}\}$ and $\{\overline{(n-1)a_j}, \overline{(n-1)b_j}\}$ must share exactly one common edge (which is removed in $C_i \vartriangle C_j$). Suppose $a_i = a_j$ and $b_i \ne b_j$, then the two edges incident to vertex $n-1$ in the H-cycle $C_i \vartriangle C_j$ are $\overline{(n-1)b_i}$ and $\overline{(n-1)b_j}$.
Now, let $P_i = C_i \setminus \{\overline{(n-1)a_i}, \overline{(n-1)b_i}\}$ ($1 \le i \le r$). Then $P_i$ is an H-path in $K_{n-1}$ with end vertices $a_i$ and $b_i$. For $1 \le i \ne j \le r$, we have $P_i \vartriangle P_j = (C_i \vartriangle C_j) \setminus \{\overline{(n-1)b_i}, \overline{(n-1)b_j}\}$, which is an H-path in $K_{n-1}$ with end vertices $b_i$ and $b_j$. This shows that $\{P_1, \dots, P_r\}$ are mutually orthogonal H-paths in $K_{n-1}$.
Denote the two end vertices of H-path $P_i$ ($1 \leq i \leq r$) as $S_i = \{a_i, b_i\}$. For $1 \leq i \neq j \leq r$, we have $|S_i \cap S_j| = 1$. By Lemma \ref{twoelement}, we obtain $S_i = \{a, b_i\}$, and $b_1, b_2, \dots, b_r$ are distinct elements of $\{0, 1, \dots, n-2\} \setminus \{a\}$. Therefore, $r \leq |\{0, 1, \dots, n-2\} \setminus \{a\}| = n-2$, which implies $H(n) \leq n-2$.
\end{proof}

If $H(n)=n-2$, we say that the complete graph $K_n$ has an optimal orthogonal H-cycle set. The existence of optimal orthogonal H-cycles in $K_n$ is closely related to that of perfect 1-factorizations, we refer the interested reader to \cite{Wagner-DM-1992, Anderson-JCT-1973, Kobayashi-GC-1989} for further details. We now present constructions of orthogonal H-cycle sets, as well as optimal orthogonal H-cycle sets, in $K_n$.

\subsection{Construction 1}

For the first construction, we need the following lemma.

\begin{lemma}[\cite{Yu-TIT-2026}]\label{H-P-cons}
For odd $n\ge 5$, let $K_n$ denote the complete graph with vertex set $V=\{0,1,\dots,n-1\}$.
Consider the following $n$ edge sets
\begin{equation}\label{E-def}
E_\lambda = \left\{ \overline{xy} \mid x,y \in V, x+y \equiv \lambda \pmod{n},~ x \not\equiv \frac{\lambda}{2} \pmod{n} \right\}, \quad 0 \leq \lambda \leq n-1.
\end{equation}
Then, for $0 \leq \lambda \neq \mu \leq n-1$, $E_\lambda \cup E_\mu$ forms an H-path in $K_n$ if and only if $\gcd(\mu - \lambda, n) = 1$, with end vertices $v_\lambda$ and $v_\mu$, where $v_\lambda \equiv \frac{\lambda}{2} \pmod{n}$ and $v_\mu \equiv \frac{\mu}{2} \pmod{n}$.
\end{lemma}

For odd $n\ge 5$, consider $K_{n+1} = K_Z$ with vertex set $Z = V \cup \{n\} = \{0, 1, \dots, n-1, n\}$, where $V$ is the vertex set of $K_n$.
Let $P$ be an H-path in $K_n$ with end vertices $a$ and $b$. By adding the edges $\overline{na}$ and $\overline{nb}$ connecting to vertex $n$ to $P$, we obtain an H-cycle in $K_{n+1} = K_Z$, denoted as $[P]$.

\begin{theorem}\label{1-F-even-cons}
For odd $n \ge 5$, let $E_\lambda$ ($0 \leq \lambda \leq n-1$) be the edge sets given by (\ref{E-def}).
Let $p$ be the smallest prime factor of $n$. Then $C_\lambda = [E_0 \cup E_\lambda] $ ($1 \leq \lambda \leq p-1$) are $p-1$ mutually orthogonal H-cycles in $K_{n+1}$. If $n$ is prime, then $C_\lambda = [E_0 \cup E_\lambda]$ ($1 \leq \lambda \leq n-1$) are $n-1$ mutually orthogonal H-cycles in $K_{n+1}$, i.e., $H(n+1) = n-1$ attains the upper bound.
\end{theorem}

\begin{proof}
By Lemma \ref{H-P-cons}, each $P_\lambda = E_0 \cup E_\lambda$ ($1 \leq \lambda \leq p-1$) is an H-path in $K_n$. Hence, clearly $C_\lambda = [P_\lambda] = [E_0 \cup E_\lambda]$ ($1 \leq \lambda \leq p-1$) is an H-cycle in $K_{n+1}$. We now prove that they are mutually orthogonal H-cycles, i.e., for $1 \leq \lambda \neq \mu \leq p-1$, $C_\lambda \vartriangle C_\mu$ is an H-cycle in $K_{n+1}$.
Since the operations $\vartriangle$ and $[\cdot]$ commute, and since $E_\lambda$ and $E_\mu$ are mutually disjoint edge sets, we have
$$
C_\lambda \vartriangle C_\mu = [E_0 \cup E_\lambda] \vartriangle [E_0 \cup E_\mu]
 = \bigl[(E_0 \cup E_\lambda) \vartriangle (E_0 \cup E_\mu)\bigr]
 = [E_\lambda \cup E_\mu].
$$
Because $1 \leq \mu - \lambda \leq p-2 \leq n-1$ and $\gcd(\mu - \lambda, n) = 1$, the set $E_\lambda \cup E_\mu$ is an H-path in $K_n$. Consequently, $C_\lambda \vartriangle C_\mu$ is an H-cycle in $K_{n+1}$. Therefore, the cycles $C_\lambda = [E_0 \cup E_\lambda]$ ($1 \leq \lambda \leq p-1$) are $p-1$ mutually orthogonal H-cycles in $K_{n+1}$. When $n$ is prime, the cycles $C_\lambda = [E_0 \cup E_\lambda]$ ($1 \leq \lambda \leq n-1$) become $n-1$ mutually orthogonal H-cycles in $K_{n+1}$, meaning that $H(n+1) = n-1$ achieves the upper bound.
\end{proof}

\begin{example}\label{E-H-C-con}
Consider $K_5$ with vertex set $V = \{0,1,2,3,4\}$, and define edge sets
$$
E_{\lambda} = \left\{ \overline{xy} \mid x,y \in \{0,1,\dots,4\}, x+y \equiv \lambda \pmod{5} \right\}, \quad 0 \leq \lambda \leq 4,
$$
with explicit sets
$$
E_0 = \{\overline{14}, \overline{23}\}, \quad E_1 = \{\overline{01}, \overline{24}\}, \quad E_2 = \{\overline{02}, \overline{34}\}, \quad E_3 = \{\overline{03}, \overline{12}\}, \quad E_4 = \{\overline{04}, \overline{13}\}.
$$
By Theorem \ref{1-F-even-cons}, we construct a set of mutually orthogonal H-cycles in $K_6$ (vertex set $Z = V \cup \{5\}$) as $\{C_\lambda \mid C_\lambda = [E_0 \cup E_\lambda], 1 \leq \lambda \leq 4\}$, where
$$
C_1 = \{\overline{01}, \overline{14}, \overline{42}, \overline{23}, \overline{35}, \overline{50}\}, \quad C_2 = \{\overline{02}, \overline{23}, \overline{34}, \overline{41}, \overline{15}, \overline{50}\},
$$$$
C_3 = \{\overline{03}, \overline{32}, \overline{21}, \overline{14}, \overline{45}, \overline{50}\}, \quad C_4 = \{\overline{04}, \overline{41}, \overline{13}, \overline{32}, \overline{25}, \overline{50}\}.
$$
It is easy to check that the set $\{C_\lambda \mid 1 \leq \lambda \leq 4\}$ is optimal.
\end{example}

\subsection{Construction 2}
Next, we present the second result, which requires the following concepts and lemmas.

\begin{definition}\label{1-F-def}
For even $n \ge 4$, a 1-factor in the complete graph $K_n$ is a set of $n/2$ pairwise disjoint edges.
Two 1-factors $F$ and $F'$ are said to be complementary if their union $F \cup F'$ forms a H-cycle in $K_n$.
\end{definition}

\begin{lemma}[\cite{Yu-TIT-2026}]\label{H-C-cons}
For odd $n \ge 3$, let $K_{X \cup Y} = K_{2n}$ denote the complete graph with vertex set $X \cup Y$, where $X = \{0,1,\dots,n-1\}$ and $Y = X + n = \{n, n+1, \dots, 2n-1\}$.
For each $0 \leq \lambda < n$, define the edge set $E'_\lambda$ in $K_Y$ as follows
\begin{equation*}
E'_\lambda = \{\overline{(i+n)(j+n)} \mid \overline{ij} \in E_\lambda\},
\end{equation*}
where $E_\lambda$ is the edge set generated in $K_X$ by (\ref{E-def}). Then, in $K_{X \cup Y} = K_{2n}$, the following edge sets are obtained
\begin{equation}\label{F-def}
\left\{\begin{array}{ll}
F_\lambda = E_\lambda \cup E'_\lambda \cup \{\overline{v_\lambda v'_\lambda}\}, & 0 \leq \lambda \leq n-1, \\
F_\mu^{\star} = \{\overline{xy} \mid x \in X, \, y \in Y, \, y-x \equiv \mu \pmod{n}\}, & 1 \leq \mu \leq n-1,
\end{array}\right.
\end{equation}
where $v_\lambda \equiv \lambda/2 \pmod{n}$ is an isolated vertex in $K_X$, and $v'_\lambda = v_\lambda + n$ is an isolated vertex in $K_Y$.
Let $p$ be the smallest prime factor of $n$. Then these $2p-1$ 1-factors, $F_{\lambda}$ ($0 \leq \lambda \leq p-1$) and $F_\mu^{\star}$ ($1 \leq \mu \leq p-1$), are mutually complementary.
\end{lemma}

\begin{theorem}\label{2-F-even-cons}
For odd $n \ge 3$, let $p$ be the smallest prime factor of $n$.
As shown in (\ref{F-def}), $F_\lambda$ ($0 \leq \lambda \leq p-1$) and $F_\mu^{\star}$ ($1 \leq \mu \leq p-1$) are 1-factors in $K_{X \cup Y} = K_{2n}$. Then
\begin{equation*}
C_\lambda = F_0 \cup F_\lambda,\;(1 \leq \lambda \leq p-1) \quad \text{and} \quad C_\mu^{\star} = F_0 \cup F_\mu^{\star},\;(1 \leq \mu \leq p-1)
\end{equation*}
are $2p-2$ mutually orthogonal H-cycles in $K_{2n}$, and consequently $H(2n) \geq 2p-2$. In particular, when $n$ is prime, we have $H(2n) = 2n-2$ (which attains the upper bound).
\end{theorem}

\begin{proof}
By Lemma \ref{H-C-cons}, we know that $\mathcal{F} = \{F_\lambda, F_\mu^{\star} \mid 0 \leq \lambda \leq p-1,\; 1 \leq \mu \leq p-1\}$ is a set of $2p-1$ mutually complementary 1-factors in $K_{X \cup Y} = K_{2n}$. That is, for any two distinct 1-factors $A$ and $B$ in $\mathcal{F}$, $A \cup B$ forms an H-cycle in $K_{2n}$. Naturally, the $\mathcal{J} = \{F_0 \cup F_\lambda,\; F_0 \cup F_\mu^{\star} \mid 1 \leq \lambda, \mu \leq p-1\}$ is a set of $2p-2$ H-cycles in $K_{2n}$.
Let $F_0 \cup A$ and $F_0 \cup B$ be two distinct H-cycles in $K_{2n}$, where $A, B \in \mathcal{F} \setminus \{F_0\}$ and $A \neq B$.
Since
$$
(F_0 \cup A) \vartriangle (F_0 \cup B) = A \cup B,
$$
it follows that $(F_0 \cup A) \vartriangle (F_0 \cup B)$ is an H-cycle in $K_{2n}$. Therefore, the H-cycles in $\mathcal{J}$ are mutually orthogonal, and the conclusion follows immediately.
\end{proof}

\begin{example}
Consider $K_{10}$ with vertex set $X \cup Y$, where $X = \{0,1,2,3,4\}$ and $Y = \{5,6,7,8,9\}$. The edge sets are defined as
\begin{align*}
E_{\lambda} &= \left\{ \overline{xy} \mid x,y \in X, x+y \equiv \lambda\pmod{5} \right\}, \\
E'_{\lambda} &= \left\{ \overline{(x+5)(y+5)} \mid \overline{xy} \in E_{\lambda} \right\},
\end{align*}
for $0 \leq \lambda \leq 4$, with explicit sets
$$
E_0 = \{\overline{14}, \overline{23}\}, \quad E_1 = \{\overline{01}, \overline{24}\}, \quad E_2 = \{\overline{02}, \overline{34}\}, \quad E_3 = \{\overline{03}, \overline{12}\}, \quad E_4 = \{\overline{04}, \overline{13}\},
$$$$
E'_0 = \{\overline{69}, \overline{78}\}, \quad E'_1 = \{\overline{56}, \overline{79}\}, \quad E'_2 = \{\overline{57}, \overline{89}\}, \quad E'_3 = \{\overline{58}, \overline{67}\}, \quad E'_4 = \{\overline{59}, \overline{68}\}.
$$
We then construct nine 1-factors in $K_{10}$
\begin{align*}
F_{\lambda} &= E_{\lambda} \cup E'_{\lambda} \cup \left\{ \overline{v_{\lambda} v'_{\lambda}} \right\}, \quad 0 \leq \lambda \leq 4, \quad v_{\lambda} \equiv \frac{\lambda}{2} \pmod{5}, \quad v'_{\lambda} = v_{\lambda} + 5, \\
F^{\star}_{\mu} &= \left\{ \overline{xy} \mid x \in X, y \in Y, y - x \equiv \mu \pmod{5} \right\}, \quad 1 \leq \mu \leq 4.
\end{align*}
Explicit 1-factors are
$$
F_0 = \{\overline{14}, \overline{23}, \overline{69}, \overline{78}, \overline{05}\}, \quad F_1 = \{\overline{01}, \overline{24}, \overline{56}, \overline{79}, \overline{38}\}, \quad F_2 = \{\overline{02}, \overline{34}, \overline{57}, \overline{89}, \overline{16}\},
$$
$$
F_3 = \{\overline{03}, \overline{12}, \overline{58}, \overline{67}, \overline{49}\}, \quad F_4 = \{\overline{04}, \overline{13}, \overline{59}, \overline{68}, \overline{27}\},
\quad
F^{\star}_1 = \{\overline{06}, \overline{17}, \overline{28}, \overline{39}, \overline{45}\},
$$
$$
F^{\star}_2 = \{\overline{07}, \overline{18}, \overline{29}, \overline{35}, \overline{46}\},
\quad
F^{\star}_3 = \{\overline{08}, \overline{19}, \overline{25}, \overline{36}, \overline{47}\}, \quad F^{\star}_4 = \{\overline{09}, \overline{15}, \overline{26}, \overline{37}, \overline{48}\}.
$$
Applying Theorem \ref{2-F-even-cons}, we obtain eight mutually orthogonal H-cycles in $K_{10}$
$$
C_{\lambda} = F_0 \cup F_{\lambda} \quad (1 \leq \lambda \leq 4), \quad C^{\star}_{\mu} = F_0 \cup F^{\star}_{\mu} \quad (1 \leq \mu \leq 4),
$$
with explicit H-cycles
$$
C_1 = \{\overline{65}, \overline{50}, \overline{01}, \overline{14}, \overline{42}, \overline{23}, \overline{38}, \overline{87}, \overline{79}, \overline{96}\}, \quad C_2 = \{\overline{61}, \overline{14}, \overline{43}, \overline{32}, \overline{20}, \overline{05}, \overline{57}, \overline{78}, \overline{89}, \overline{96}\},
$$
$$
C_3 = \{\overline{67}, \overline{78}, \overline{85}, \overline{50}, \overline{03}, \overline{32}, \overline{21}, \overline{14}, \overline{49}, \overline{96}\}, \quad C_4 = \{\overline{68}, \overline{87}, \overline{72}, \overline{23}, \overline{31}, \overline{14}, \overline{40}, \overline{05}, \overline{59}, \overline{96}\},
$$
$$
C^{\star}_1 = \{\overline{60}, \overline{05}, \overline{54}, \overline{41}, \overline{17}, \overline{78}, \overline{82}, \overline{23}, \overline{39}, \overline{96}\}, \quad C^{\star}_2 = \{\overline{64}, \overline{41}, \overline{18}, \overline{87}, \overline{70}, \overline{05}, \overline{53}, \overline{32}, \overline{29}, \overline{96}\},
$$
$$
C^{\star}_3 = \{\overline{63}, \overline{32}, \overline{25}, \overline{50}, \overline{08}, \overline{87}, \overline{74}, \overline{41}, \overline{19}, \overline{96}\}, \quad C^{\star}_4 = \{\overline{62}, \overline{23}, \overline{37}, \overline{78}, \overline{84}, \overline{41}, \overline{15}, \overline{50}, \overline{09}, \overline{96}\}.
$$
It is easy to check that the set $\{C_\lambda, C^{\star}_{\lambda}\mid 1 \leq \lambda \leq 4\}$ is optimal.
\end{example}

\subsection{Construction 3}

Recently, in \cite{ChengYY-arxiv-2026}, the authors addressed the problem of perfect 1-factorizations in complete graphs and established the following important proposition: for even $n$ with $n-r$ being an odd prime, $K_n$ admits $n-r$ mutually complementary 1-factors. The proof is constructive. In their construction, the vertex set is partitioned as $R \cup S$, where $R=\{u_{-s}, u_{-s+1}, \dots, u_0, \dots, u_{s-1}, u_s\}$ (of size $r$) and $S$ is identified with $\mathbb{Z}_p=\{-q, -q+1, \dots, q-1, q \}$, with $p=n-r$, $q=(p-1)/2$, and $s=(r-1)/2$. For each $d\in\mathbb{Z}_p$, they define a 1-factor $M_d = A_d \cup B_d$, where
\begin{align*}
A_d &= \bigl\{\overline{u_j\,(j+d)}\mid -s \le j \le s\bigr\},\\
B_d &= \bigl\{\overline{(-j+d)\,(j+d)}\mid s+1 \le j \le q\bigr\},
\end{align*}
with all labels in $S$ taken modulo $p$. These 1-factors are pairwise edge-disjoint and any two of them form an H-cycle.
This construction is particularly relevant to our sequence design, as it provides a systematic way to generate a large family of mutually complementary 1-factors. However, the vertex set used in the proof of \cite{ChengYY-arxiv-2026} (namely $R \cup \mathbb{Z}_p$) is not directly compatible with our standard vertex set $\{0,1,\dots,n-1\}$ for the complete graph $K_n$. To bridge this gap, we reformulate the edge sets $A_d$ and $B_d$ in terms of the vertex set $\{0,1,\dots,n-1\}$.

\begin{lemma}[\cite{ChengYY-arxiv-2026}]\label{lem-rotational-matchings}
For even $n \ge 4$, let $r$ be an odd integer with $1\le r\le n/2$ such that $p=n-r$ is an odd prime.
Let $K_n$ denote the complete graph with vertex set $V=\{0,1,\ldots,n-1\}$,
and let $s=(r-1)/2$. For each $0\le d\le p-1$, define edge sets
\begin{align}
A_d &=\big\{\overline{(j+s)(r+\ell)}\mid  \ell\equiv j+d\pmod p,\ -s\le j\le s\big\},\\
B_d &=\big\{\overline{(r+\ell_1)(r+\ell_2)}\mid
       \ell_1\equiv -j+d \pmod p, \ell_2\equiv j+d \pmod p, s+1\le j\le (p-1)/2\big\}.
\end{align}
Put $M_d=A_d\cup B_d$. Then the $p$ 1-factors $M_d$ ($0\le d\le p-1$) are pairwise edge-disjoint 1-factors, and the union of any two of them is an H-cycle of $K_n$.
\end{lemma}

\begin{theorem}\label{3-F-even-cons}
For even $n \ge 4$, let $r$ be an odd integer with $1\le r\le n/2$ such that $p=n-r$ is an odd prime.
Let $M_d=A_d\cup B_d$ $(0\le d \le p-1)$ be 1-factors given by Lemma \ref{lem-rotational-matchings}. Then
\begin{equation*}
C_\lambda = M_0 \cup M_\lambda,\;(1 \leq \lambda \leq p-1)
\end{equation*}
are $p-1$ mutually orthogonal H-cycles in $K_{n}$, and consequently $H(n) \geq p-1$. In particular, when $r=1$ and $p=n-r$ is odd prime, we have $H(n) = n-2$, thus attaining the upper bound.
\end{theorem}

\begin{proof}
This follows similarly to the proof of Theorem \ref{2-F-even-cons}. We omit the details.
\end{proof}

\begin{example}
Set $n=8, r=1$. Let $K_{8}$ be the complete graph with vertex set $\{0,1,\dots,7\}$. Then $p=7$, $s=0$. For $0\le d\le 6$, define $M_d=A_d\cup B_d$ as in Lemma \ref{lem-rotational-matchings}. The seven 1-factors are
\begin{align*}
M_0=\{&\overline{01},\overline{27},\overline{36},\overline{45}\},~
M_1=\{\overline{02},\overline{13},\overline{47},\overline{56}\},\\
M_2=\{&\overline{03},\overline{24},\overline{15},\overline{67}\},~
M_3=\{\overline{04},\overline{35},\overline{26},\overline{17}\},\\
M_4=\{&\overline{05},\overline{46},\overline{37},\overline{12}\},~
M_5=\{\overline{06},\overline{57},\overline{14},\overline{23}\},\\
M_6=\{&\overline{07},\overline{16},\overline{25},\overline{34}\}.
\end{align*}
By Theorem \ref{3-F-even-cons}, $C_\lambda=M_0\cup M_\lambda$ ($1\le\lambda\le 6$) are 6 mutually orthogonal H-cycles of $K_{8}$, i.e.,
\begin{align*}
C_1=\{&\overline{01},\overline{27},\overline{36},\overline{45},\overline{02},\overline{13},\overline{47},\overline{56}\},~
C_2=\{\overline{01},\overline{27},\overline{36},\overline{45},\overline{03},\overline{24},\overline{15},\overline{67}\},\\
C_3=\{&\overline{01},\overline{27},\overline{36},\overline{45},\overline{04},\overline{35},\overline{26},\overline{17}\},~
C_4=\{\overline{01},\overline{27},\overline{36},\overline{45},\overline{05},\overline{46},\overline{37},\overline{12}\},\\
C_5=\{&\overline{01},\overline{27},\overline{36},\overline{45},\overline{06},\overline{57},\overline{14},\overline{23}\},~
C_6=\{\overline{01},\overline{27},\overline{36},\overline{45},\overline{07},\overline{16},\overline{25},\overline{34}\}.
\end{align*}
It is easy to check that the set $\{C_\lambda\mid 1 \leq \lambda \leq 6\}$ is optimal.
\end{example}

\section{Construction of Low PAPR and Low Time-Domain Cross-Correlation Sequence Sets}\label{s5}

Now we return to the main focus of this paper, which is constructing complementary orthogonal sequence sets. We will employ the orthogonal H-cycles in complete graphs constructed in the previous section to design complementary orthogonal sequence sets.

Note that every generalized Boolean function $f=f(x_0,x_1,\dots,x_{n-1}):\{0,1\}^n\rightarrow\mathbb{Z}_q$ can be expressed as a polynomial in $\mathbb{Z}_q[x_0,x_1,\dots,x_{n-1}]$.
If its algebraic degree is at most 1, such an $f$ is called an affine function, i.e.,
$$l(x_0,x_1,\dots,x_{n-1})=\sum_{j=0}^{n-1}c_j x_j+c,\qquad c_j,c\in\mathbb{Z}_q.$$
The set of all affine functions is denoted by $L(n,q)$, and its size is $|L(n,q)|=q^{n+1}$.

Our main construction framework is given below.

\begin{theorem}\label{Orth-ccSs}
For even $n\ge 6$, let $r\ge 2$, and let $\mathcal{C}=\{C_1,C_2,\dots,C_r\}$ be a set of mutually orthogonal H-cycles in the complete graph $K_n$ with vertex set $\{0,1,\dots,n-1\}$.
For any even $q \geq2$, we define a family of quadratic generalized Boolean functions $Q_\lambda,f_\lambda:\,\,\{0,1\}^n\rightarrow\mathbb{Z}_q,\,\,\,1\leq\lambda\leq r$, as follows
\begin{equation}\nonumber
\left\{\begin{array}{ll}
Q_\lambda(x_0,x_1,\dots,x_{n-1})=\frac{q}{2}\sum\limits_{\overline{ab}\in C_\lambda}x_ax_b,\\
f_\lambda(x_0,x_1,\dots,x_{n-1})=Q_\lambda(x_0,x_1,\dots,x_{n-1})+l_\lambda(x_0,x_1,\dots,x_{n-1}),\,\,\,l_\lambda\in L(n,q).
\end{array}\right.
\end{equation}
This generates a family of $q$-ary sequences of length $N=2^n$, $\mathcal{A}=\{\mathbf{A}_\lambda\,|\,1\leq\lambda\leq r\}$. Then $\mathcal{A}$ is a complementary orthogonal sequence set satisfying $\delta_{\max}(\mathcal{A})\leq\sqrt{4N}$ and $\text{PAPR}(\mathcal{A})\leq 4$.
\end{theorem}

\begin{proof}
For each $\lambda$ with $1\leq\lambda\leq r$, it follows from Lemma \ref{L-GDJ} that all $\mathbf{A}_\lambda$ are complementary sequences. Consequently, we have $\text{PAPR}(\mathcal{A})=\max\{\text{PAPR}(\mathbf{A}_\lambda)\mid 1\leq \lambda\leq r\}\leq4$. For any pair $1\leq\lambda\neq \mu\leq r$, we need to prove that $\mathbf{A}_\lambda\odot\mathbf{A}_\mu^*$ is a complementary sequence. By definition,
\begin{equation}\label{q-ary-gbf-odot}
\mathbf{A}_\lambda\odot\mathbf{A}_\mu^*=(\omega^{f_\lambda(0)-f_\mu(0)},\omega^{f_\lambda(1)-f_\mu(1)},\dots,\omega^{f_\lambda(N-1)-f_\mu(N-1)}),\,\,\,\omega=e^{2\pi\sqrt{-1}/q},\,\,N=2^n,
\end{equation}
where the sequence $\big(f_\lambda(0)-f_\mu(0),f_\lambda(1)-f_\mu(1),\dots,f_\lambda(N-1)-f_\mu(N-1)\big)$ over $\mathbb{Z}_q$ is generated by the function $f_\lambda(x_0,x_1,\dots,x_{n-1})-f_\mu(x_0,x_1,\dots,x_{n-1})$. Note that
\begin{eqnarray}\label{defpolyofbi}
&&f_\lambda(x_0,x_1,\dots,x_{n-1})-f_\mu(x_0,x_1,\dots,x_{n-1})\nonumber\\
&&\,\,\,\,\,\,\,=\frac{q}{2}\Big(\sum\limits_{\overline{ab}\in C_\lambda}x_ax_b-\sum\limits_{\overline{ab}\in C_\mu}x_ax_b\Big)+ l(x_0,x_1,\dots,x_{n-1})\,\,\,(l\in L(n,q)) \nonumber \\
&&\,\,\,\,\,\,\,=\frac{q}{2}\Big(\sum\limits_{\overline{ab}\in C_\lambda}x_ax_b+\sum\limits_{\overline{ab}\in C_\mu}x_ax_b\Big)+l(x_0,x_1,\dots,x_{n-1}) \nonumber\\
&&\,\,\,\,\,\,\,\qquad(\text{since } \frac{q}{2}\cdot 2 \equiv 0 \pmod{q}) \nonumber\\
&&\,\,\,\,\,\,\,=\frac{q}{2}\sum\limits_{\overline{ab}\in {(C_\lambda\cup C_\mu)}\setminus(C_\lambda\cap C_\mu)}x_ax_b+l(x_0,x_1,\dots,x_{n-1}) \nonumber \\
&&\,\,\,\,\,\,\,=\frac{q}{2}\sum\limits_{\overline{ab}\in {C_\lambda\vartriangle C_\mu}}x_ax_b+l(x_0,x_1,\dots,x_{n-1}).
\end{eqnarray}
By assumption, $C_\lambda\vartriangle C_\mu$ is an H-cycle in $K_n$. Therefore, we can immediately conclude that $\mathbf{A}_\lambda\odot\mathbf{A}_\mu^*$ is a complementary sequence. Hence, $\mathcal{A}$ is a complementary orthogonal sequence set, and we have
$$R_{\max}(\mathbf{A}_\lambda,\mathbf{A}_\mu)=\sqrt{N\cdot\text{PAPR}(\mathbf{A}_\lambda\odot \mathbf{A}_\mu^*)}\leq\sqrt{4N},$$
as well as
$$\delta_{\max}(\mathcal{A})= \max\{R_{\max}(\mathbf{A}_\lambda,\mathbf{A}_\mu)\mid 1\leq\lambda\neq \mu \leq r\}\leq\sqrt{4N}.$$
\end{proof}

Based on the construction framework of complementary orthogonal sequence sets, combined with Theorem \ref{1-F-even-cons}, \ref{2-F-even-cons} and \ref{3-F-even-cons}, we can obtain the following results.

\begin{corollary}\label{res-1}
Let $\mathcal{C}=\{C_1,C_2,\dots,C_{p-1}\}$ be the orthogonal H-cycle set constructed in Theorem \ref{1-F-even-cons}. Applying it to Theorem \ref{Orth-ccSs}, we obtain a $q$-ary complementary orthogonal sequence set $\mathcal{A}=\{\mathbf{A}_\lambda \mid 1\leq\lambda\leq p-1\}$ of length $N=2^n$, satisfying $\delta_{\max}(\mathcal{A})\leq\sqrt{2^{n+2}}$ and $\text{PAPR}(\mathcal{A})\leq 4$.
Here, $q\ge 2$ is even, $n\ge 6$ is even, and $p$ is the smallest prime factor of $n-1$.
\end{corollary}

\begin{corollary}\label{res-2}
Let $\mathcal{C}=\{C_1,C_2,\dots,C_{2p-2}\}$ be the orthogonal H-cycle set constructed in Theorem \ref{2-F-even-cons}. Applying it to Theorem \ref{Orth-ccSs}, we obtain a $q$-ary complementary orthogonal sequence set $\mathcal{A}=\{\mathbf{A}_\lambda \mid 1\leq\lambda\leq 2p-2\}$ of length $N=2^{2n}$, satisfying $\delta_{\max}(\mathcal{A})\leq 2^{n+1}$ and $\text{PAPR}(\mathcal{A})\leq 4$.
Here, $q\ge 2$ is even, $n\ge 3$ is odd, and $p$ is the smallest prime factor of $n$.
\end{corollary}

\begin{corollary}\label{res-3}
Let $\mathcal{C}=\{C_1,C_2,\dots,C_{p-1}\}$ be the orthogonal H-cycle set constructed in Theorem \ref{3-F-even-cons}. Applying it to Theorem \ref{Orth-ccSs}, we obtain a $q$-ary complementary orthogonal sequence set $\mathcal{A}=\{\mathbf{A}_\lambda \mid 1\leq\lambda\leq p-1\}$ of length $N=2^{n}$, satisfying $\delta_{\max}(\mathcal{A})\leq \sqrt{2^{n+2}}$ and $\text{PAPR}(\mathcal{A})\leq 4$.
Here, $q\ge 2$ is even, $n\ge 4$ is even, and $p=n-r$ is an odd prime with $1\le r\le n/2$.
\end{corollary}

\begin{remark}
Corollary \ref{res-1}, \ref{res-2}, and \ref{res-3} each provide complementary orthogonal sequence sets with different parameter regimes. Specifically, Corollary \ref{res-1} yields a $(p_1-1, 2^n, \delta_1,\gamma)$-sequence set for even $n \ge 6$, where $p_1$ is the smallest prime factor of $n-1$, $\delta_1\le \sqrt{2^{n+2}}$, and $\gamma \le 4$. Corollary \ref{res-2} yields a $( 2p_2-2, 2^{2m}, \delta_2,\gamma)$-sequence set for odd $m \ge 3$, where $p_2$ is the smallest prime factor of $m$, $\delta_2\le 2^{m+1}$, and $\gamma\le 4$. Corollary \ref{res-3} yields a $( p_3-1, 2^n, \delta_3,\gamma)$-sequence set for even $n \ge 4$, where $p_3=n-r$ is an odd prime with $1\le r\le n/2$, $\delta_3\le \sqrt{2^{n+2}}$, and $\gamma\le 4$.
Although the resulting sequence sets may share identical parameters for certain values of $n$, they are generally distinct, as they are derived from different orthogonal H-cycle constructions given in Theorems \ref{1-F-even-cons}, \ref{2-F-even-cons}, and \ref{3-F-even-cons}, respectively. For the same $n$, these constructions complement each other. For instance, when $n=16$, Corollary \ref{res-1} only yields a set of size $2$ (since $p_1=3$), whereas Corollary \ref{res-3} with $r=3$ (so $p_3=13$) yields a set of size $12$, offering a substantially larger family. In general, Corollary \ref{res-3} provides more flexibility through the choice of $r$, which allows different odd primes $p_3=n-r$ to be selected, thereby producing larger set sizes than Corollary \ref{res-1} for certain even $n$.
\end{remark}

Finally, we provide an example to illustrate the performance of the constructed sequence set.

\begin{example}\label{E-H-C-con-syt}
Let $\mathcal{C}=\{C_1, C_2, C_3, C_{4}\}$ be the optimal orthogonal H-cycle set in $K_6$ given in Example \ref{E-H-C-con}, i.e.,
$$
\begin{aligned}
C_1 &= \{\overline{01}, \overline{14}, \overline{42}, \overline{23}, \overline{35}, \overline{50}\},\\
C_2 &= \{\overline{02}, \overline{23}, \overline{34}, \overline{41}, \overline{15}, \overline{50}\},\\
C_3 &= \{\overline{03}, \overline{32}, \overline{21}, \overline{14}, \overline{45}, \overline{50}\},\\
C_4 &= \{\overline{04}, \overline{41}, \overline{13}, \overline{32}, \overline{25}, \overline{50}\}.
\end{aligned}
$$
Furthermore, in Theorem \ref{Orth-ccSs} set $q=2$, $l_1(x_0,x_1,x_2,x_3,x_4,x_5)=x_5$, $l_2(x_0,x_1,x_2,x_3,x_4,x_5)=x_4$, $l_3(x_0,x_1,x_2,x_3,x_4,x_5)=x_5$, and $l_4(x_0,x_1,x_2,x_3,x_4,x_5)=x_2+x_5$. Then, using the orthogonal H-cycles $C_1, C_2, C_3, C_{4}$ in $K_6$, we obtain a sequence set $\mathcal{A}=\{\mathbf{A}_1, \mathbf{A}_2, \mathbf{A}_3, \mathbf{A}_{4}\}$ of size 4 and length 64. The specific sequences are as follows.
\begin{align*}
\begin{split}
\mathbf{A}_1=&(+++-+ ++-++ +---- +++-+ --+-+ +-+++ -+\\
&-+- --+-- +-++- +---+ +++-- -+--- +---),\\
\mathbf{A}_2=&(+++++ -+-++ ++-+- +--++ -++-+ +---+ +-\\
&+-- +++-- +--+- -++-+ -+--- -+-+- ----),\\
\mathbf{A}_3=&(+++++ +--+- +--++ -++-- +++++ --+-+ -+\\
&-+- +-++- ----+ +--+- -++-+ -++-- ----),\\
\mathbf{A}_4=&(++++- ---++ --++- -+--+ -++-+ -+-+- +-\\
&-+- +-+-+ -++-+ --+-- ++--+ +---- ++++).
\end{split}
\end{align*}
Here the symbols $+$ and $-$ denote $+1$ and $-1$, respectively.
A simple MATLAB program verifies that $\delta_{\max}(\mathcal{A})=16$ and $\text{PAPR}(\mathcal{A})=3.84$. Therefore, we obtain a $(4,64,16,3.84)$-complementary orthogonal sequence set, which exhibits low PAPR and low time-domain cross-correlation.
\end{example}

\section{Concluding Remarks}\label{s7}
This paper investigates the design of sequence sets with low PAPR and low time-domain cross-correlation. By introducing the concept of orthogonal H-cycles in the complete graph $K_n$ and combining it with generalized Boolean functions, we propose a construction method for $q$-ary complementary orthogonal sequence sets that simultaneously achieves low PAPR and low time-domain cross-correlation, where $q$ is any even. Furthermore, we establish a theoretical upper bound, $H(n)$, on the maximum number of orthogonal H-cycles in $K_n$, and provide three specific construction schemes for orthogonal H-cycle sets applicable to even $n$.
Based on these, three classes of complementary orthogonal sequence sets are constructed with parameters $(p_1-1, 2^n, \delta_1, \gamma)$, $(2p_2-2, 2^{2m}, \delta_2, \gamma)$, and $(p_3-1, 2^{n'}, \delta_3, \gamma)$,
where $n\ge 6$ and $n'\ge 4$ are even, $m\ge 3$ is odd, $p_1$ and $p_2$ are the smallest prime factors of $n-1$ and $m$, respectively, and $p_3=n'-r$ is an odd prime with $1\le r\le n'/2$. Moreover, $\gamma \le 4$, $\delta_1\le \sqrt{2^{n+2}}$, $\delta_2\le 2^{m+1}$, and $\delta_3\le \sqrt{2^{n'+2}}$.
Notably, when $n$ and $m$ are primes, the sizes of the constructed sequence sets from the first two classes reach the aforementioned theoretical upper bound for orthogonal H-cycles, while still maintaining low time-domain cross-correlation values. The third class offers additional flexibility through the choice of $r$, which allows different odd primes $p_3=n'-r$ to be selected, and for certain even $n'$ it yields larger set sizes than the first class. Compared with existing work, our method can generate sequence sets with new lengths that possess low PAPR and low time-domain cross-correlation.

\end{document}